\documentclass[twocolumn,aps,pra,superscriptaddress,amsmath,amssymb,floatfix,longbibliography]{revtex4-1}
\usepackage[latin9]{inputenc}
\usepackage{amsmath}
\usepackage{graphicx}

\makeatletter

\providecommand{\tabularnewline}{\\}

\usepackage{bm}
\usepackage{booktabs}

\makeatother

\begin{document}
\title{Gaussian pair fluctuations in an exactly solvable $p$-wave Fermi
superfluid}
\author{Xia-Ji Liu}
\affiliation{Centre for Quantum Technology Theory, Swinburne University of Technology,
Melbourne, Victoria 3122, Australia}
\author{Hui Hu}
\affiliation{Centre for Quantum Technology Theory, Swinburne University of Technology,
Melbourne, Victoria 3122, Australia}
\date{\today}
\begin{abstract}
A long-standing expectation in the BEC-BCS crossover is that Gaussian
pair fluctuation (GPF) theory provides a controlled description at
both ends of the crossover and, consequently, should remain quantitatively
reliable throughout the strongly interacting regime. In the BCS limit,
GPF theory improves upon mean-field theory by incorporating the leading
interaction correction, while in the BEC limit it reduces to the Bogoliubov
theory of weakly interacting bosons. Here, we put this expectation
to a stringent test using a one-dimensional spin-polarized Fermi gas
with a $p$-wave contact interaction, which is exactly solvable. Through
Bose-Fermi duality, this system maps onto the Lieb-Liniger Bose gas,
with weakly attractive fermions corresponding to strongly repulsive
bosons and strongly attractive fermions to weakly interacting bosons.
Thus, both limits of the fermionic crossover are weakly coupled in
their bosonic dual description, despite the strong bare fermionic
interaction in one of these limits. The benchmark, however, requires
an important subtlety, that is, the fermionic field theory dual to
the Lieb-Liniger gas contains a marginal three-body coupling. We show
that omitting this coupling leads to a logarithmic ultraviolet divergence
in the GPF grand thermodynamic potential. Upon including it, GPF theory
reproduces both asymptotic limits exactly, capturing the leading interaction
energy on the BCS side, which is absent in mean-field theory, and
the Lee-Huang-Yang correction on the other side of weakly interacting
bosons. Remarkably, GPF theory also accurately describes the crossover
regime, reproducing the exact ground-state energy, chemical potential,
and Tan's contact to within a few percent, while mean-field theory
overestimates the ground-state energy by as much as $50\%$. These
results demonstrate that the controlled nature of GPF theory in both
weak-coupling limits translates into quantitative accuracy across
the strongly interacting crossover, and establish the one-dimensional
$p$-wave Fermi gas as a stringent benchmark for theories of strongly
correlated quantum gases. 
\end{abstract}
\maketitle

\section{Introduction}

Strongly interacting Fermi gases provide a versatile platform for
exploring quantum many-body physics \citep{Giorgini2008,Bloch2008,Randeria2014}.
With Feshbach resonances \citep{Chin2010}, the interaction between
ultracold fermions can be tuned to realize a smooth crossover from
a Bose-Einstein condensate (BEC) of tightly bound molecules to a Bardeen-Cooper-Schrieffer
(BCS) superfluid of weakly bound Cooper pairs \citep{Randeria2014}.
Precision measurements of their thermodynamic properties \citep{Nascimbene2010,Horikoshi2010,Ku2012,Horikoshi2017}
have provided valuable insights into strongly correlated fermionic
matter more broadly, including nuclear matter and high-$T_{c}$ superconductors
\citep{Ohashi2020}.

Developing a quantitatively reliable theory of the BEC-BCS crossover
remains a long-standing challenge \citep{Randeria2014}. The BCS mean-field
theory \citep{Eagles1969,Leggett1980} captures the crossover qualitatively
but is not quantitative, since it neglects the pair fluctuations that
dominate at strong coupling. Beyond mean-field, no small parameter
is available to control systematic approximations, and field-theoretical
approaches mostly rely on the many-body $T$-matrix or ladder approximation\citep{Nozieres1985,SadeMelo1993,Ohashi2003,Pieri2004,Hu2006,Haussmann2007,Diener2008,Hu2008,Tajima2017,Mulkerin2016}.
The simplest of them, the Gaussian pair fluctuation (GPF) theory \citep{Hu2006,Diener2008,He2015,Hu2018},
adds the quadratic fluctuations of the pairing field about the mean-field
saddle point. A long-standing argument for the validity of this approach
is based on its behavior in the two limiting regimes of the crossover
\citep{Hu2006,Diener2008,Randeria2014}. Although the crossover itself
has no small parameter, both of its ends are weakly coupled. In the
BCS limit, GPF theory captures the leading interaction correction
(Hartree-Fock contribution) to the ideal Fermi gas, thereby improving
upon mean-field theory at weak coupling. In the opposite BEC limit,
the bare attraction between fermions is strong, but the resulting
molecules form a weakly interacting Bose gas, and the GPF theory reduces
to its Bogoliubov theory, including the Lee-Huang-Yang correction
\citep{Hu2006,Diener2008}. This leads to the appealing expectation
that a theory with well-controlled limits on both sides of the crossover
should also provide a reliable interpolation through the strongly
interacting regime in between. Testing this expectation requires a
reliable benchmark at the crossover. Quantum Monte Carlo (QMC) simulations
\citep{Forbes2011,Gandolfi2011,VanHoucke2012,Rossi2018} and experiments
\citep{Ku2012,Horikoshi2017} provide such benchmarks in three dimensions
(3D), although their accuracy is still limited. Another possibility
is the exact solutions for superfluid Fermi gases. These exact solutions
are rare but offer an excellent opportunity to quantitatively assess
the strong-coupling theories. 

\begin{figure*}[t]
\centering{}\includegraphics[width=0.9\textwidth]{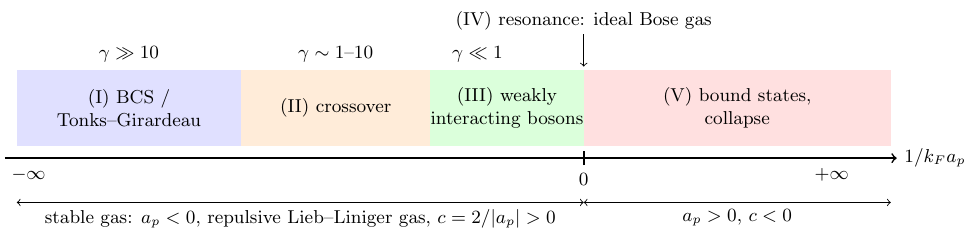} \caption{Regimes of the spin-polarized 1D $p$-wave Fermi gas at zero temperature,
as a function of $1/k_{F}a_{p}$. The stable gas, $a_{p}<0$, is dual
to the repulsive Lieb-Liniger gas with $c=2/|a_{p}|$ and the interaction
parameter $\gamma=2\pi/(k_{F}|a_{p}|)$. It extends from the BCS (Tonks-Girardeau)
limit (I) through the crossover (II) and the weakly interacting Bose
regime (III) to the resonance (IV), where the dual bosons are non-interacting.
For $a_{p}>0$ (V) the dual bosons attract and the gas collapses.}
\label{fig1} 
\end{figure*}

In this respect, the one-dimensional odd-wave (or $p$-wave) interacting
fermions provide a particularly interesting example. A $p$-wave superfluid
of spin-polarized fermions is the simplest topological superfluid
\citep{Kitaev2001,Read2000}, and $p$-wave Feshbach resonances have
been studied extensively in ultracold atoms \citep{Luciuk2016,AhmedBraun2021,Venu2023,Marcum2020}.
Although resonantly interacting $p$-wave Fermi gas in 3D is susceptible
to strong three-body losses in contrast to the $s$-wave case, the
loss can be suppressed under quasi-one-dimensional (1D) confinement
\citep{Marcum2020,Granger2004}. In 1D, the spin-polarized Fermi gas
with a $p$-wave contact interaction is exactly solvable \citep{Cheon1999,Girardeau2004,Bender2005,Imambekov2010}.
This solvability follows from the Bose-Fermi duality \citep{Girardeau1960,Cheon1999},
which maps the interacting fermionic system onto the Lieb-Liniger
model of bosons with a contact interaction \citep{Lieb1963}. As a
result, its ground-state properties can be obtained using the Bethe
ansatz, while its thermodynamics can be determined exactly through
the Yang-Yang formalism \citep{Yang1969,Takahashi1999}.

\begin{table*}[!t]
\caption{The regimes of Fig.~\ref{fig1}, the exact energy per particle, and
what the mean-field and GPF theories give there.}
\label{tab:regimes} 
\begin{ruledtabular}
\centering{}%
\begin{tabular}{llllll}
 & regime  & $\gamma$  & exact $E/N$  & mean field  & GPF\tabularnewline
\hline 
I  & BCS / Tonks-Girardeau  & $\gg10$  & $\frac{\varepsilon_{F}}{3}\bigl(1-\frac{4}{\gamma}+\frac{12}{\gamma^{2}}\bigr)$  & $\frac{\varepsilon_{F}}{3}$ + exponentially small  & $-4/\gamma$ exact; $\frac{52}{3\gamma^{2}}$\tabularnewline
II  & crossover  & $1$--$10$  & numerical  & up to about $+50\%$  & within about $2\%$\tabularnewline
III  & weakly interacting bosons  & $\ll1$  & $n^{2}\bigl(\gamma-\frac{4}{3\pi}\gamma^{3/2}+0.065\gamma^{2}\bigr)$  & $n^{2}\bigl(\gamma-\frac{1}{8}\gamma^{2}\bigr)$  & $\gamma$, $\gamma^{3/2}$ exact; $0.122\gamma^{2}$\tabularnewline
IV  & resonance  & $0$  & $0$  & exact  & exact\tabularnewline
V  & bound states  & $c<0$  & collapse (McGuire's cluster) & --  & --\tabularnewline
\end{tabular}
\end{ruledtabular}

\end{table*}

A 1D $p$-wave interacting polarized Fermi gas can have different
regimes, as summarized in Fig.~\ref{fig1} and Table~\ref{tab:regimes}.
The interaction is attractive for both signs of the odd-wave scattering
length $a_{p}$, and the sign decides whether a two-body bound state
exists. On the stable side, $a_{p}<0$, the Bose-Fermi duality interchanges
the weak- and strong-coupling limits. In particular, weakly attractive
fermions map onto strongly repulsive, fermionized bosons, corresponding
to the Tonks-Girardeau gas {[}regime (I){]}. As the attraction increases,
the system crosses over from a BCS-like state to a condensate of pairs
{[}regimes (II) and (III){]} \citep{Imambekov2010,PanChenCui2018,Yin2018}.
In regime (III) the strongly interacting fermions are dual to a weakly
interacting Bose gas with the same particle density and mass. Importantly,
these bosons are not molecular dimers, since no two-body bound state
exists for $a_{p}<0$. At resonance (IV), the dual bosons are noninteracting,
leading to vanishing energy and chemical potential, and a Lorentzian-shape
fermion momentum distribution \citep{Bender2005}. Unlike in the two-component
$s$-wave gas, the resonance is therefore the end point of the stable
crossover rather than the mid-point. For $a_{p}>0$ {[}regime (V){]},
there is a two-body bound state, but the dual bosons attract, resulting
in a collapsed many-body ground state known as McGuire's cluster \citep{McGuire1964}.
Each end of the stable crossover is weakly coupled, with a small parameter
$1/\gamma$ in regime (I) and $\sqrt{\gamma}$ in regime (III), despite
the strong bare attraction between the fermions in regime (III).

This is precisely the structure assumed in the argument above: a weakly
interacting Fermi gas at one end, a weakly interacting Bose gas at
the other, and a strongly interacting crossover in between. The 1D
$p$-wave Fermi gas therefore provides an ideal, exactly solvable
setting in which to test our expectation mentioned earlier, allowing
the theory to be examined systematically in both limiting regimes
and quantitatively throughout the crossover. A quantitative test of
this expectation, however, is not trivial. Sekino and Nishida demonstrated
that the fermionic field theory dual to the Lieb-Liniger model necessarily
contains, in addition to the two-body $p$-wave interaction, a marginal
three-body coupling $v_{3}=2$ \citep{Sekino2021}. Recent mean-field
\citep{Tajima2022,GuoTajima2022,Tajima2023} and related studies \citep{GuoTajima2023,Tajima2024,Guo2026}
of the 1D $p$-wave superfluid have considered only the two-body interaction
and have left the role of three-body coupling on its thermodynamics
largely unexplored.

In this work, we include the three-body coupling and systematically
test the GPF theory against the exact solution across the entire stable
crossover at zero temperature. We obtain three main results. First,
the three-body coupling is essential even for the mathematical consistency
of the GPF theory. In its absence, the GPF grand thermodynamic potential
exhibits a logarithmic divergence with the momentum cutoff. Second,
upon including this coupling, the GPF theory becomes controlled in
both limiting regimes of the crossover. It correctly reproduces the
exact leading-order energy correction of the weakly attractive Fermi
gas, which is absent in mean-field theory, as well as the Lee-Huang-Yang
correction of the weakly interacting Bose gas. Third, and most remarkably,
the GPF theory remains quantitatively accurate throughout the strongly
interacting crossover, reproducing the exact energy, chemical potential,
and Tan's contact, to within approximately a few percent. By contrast,
mean-field theory, despite being exact at resonance, deviates from
the exact results by as much as about $50\%$ away from resonance.

The rest of the paper is organized as follows. In Sec.~\ref{sec:model}
we introduce the model and its exact solution. Sections~\ref{sec:MF}
and \ref{sec:GPF} present the mean-field and GPF theories, including
the role of the three-body coupling in the ultraviolet. The equation
of state and the contact are compared with the exact results in Sec.~\ref{sec:results},
and discussed in Sec.~\ref{sec:discussion}. Finally, we conclude
in Section~\ref{sec:conclusions}.

\section{Model and exact solution}

\label{sec:model} We consider spin-polarized fermions in 1D and take
the units $\hbar=2m=1$. The odd-wave pair field is $\varphi=\psi(-i\overleftrightarrow{\partial_{x}})\psi$,
with $A\overleftrightarrow{\partial}B\equiv[A\,\partial B-(\partial A)B]/2$
\cite{Sekino2021}. After the Hubbard-Stratonovich transformation
with a pairing field $\Delta$, the grand-canonical Hamiltonian density
of Sekino and Nishida \citep{Sekino2021} is given by 
\begin{equation}
\mathcal{H}=\psi^{\dagger}(-\partial_{x}^{2}-\mu)\psi-\frac{|\Delta|^{2}}{2g}-\frac{1}{2}\bigl(\Delta^{\dagger}\varphi+\varphi^{\dagger}\Delta\bigr)-\lambda|\Delta|^{2}\psi^{\dagger}\psi.\label{eq:H}
\end{equation}
The bare coupling $g$ can be regularized according to, 
\begin{equation}
\frac{1}{g}=\frac{1}{4a_{p}}-\frac{\Lambda}{2\pi},\label{eq:renorm}
\end{equation}
where $\Lambda$ is the high-energy momentum cutoff and $a_{p}$ is
the odd-wave scattering length, defined by the two-body scattering
amplitude $k\cot\delta_{p}=-1/a_{p}$. The last term of Eq.~(\ref{eq:H})
generates the three-body contact coupling $-\lambda g^{2}\varphi^{\dagger}\psi^{\dagger}\psi\varphi$,
with $\lambda=v_{3}/8$. Integrating out the pairing field $\Delta$
at $\lambda=0$ gives the two-body $p$-wave contact interaction.
The dual theory of the Lieb-Liniger gas has $v_{3}=2$, i.e., $\lambda=1/4$
\citep{Sekino2021}. At this particular value, the fermion-dimer scattering
amplitude is free from logarithmic cutoff dependence, and no additional
length scale is required.

The Bose-Fermi mapping relates the fermions with scattering length
$a_{p}<0$ to the Lieb-Liniger bosons, 
\begin{equation}
\begin{aligned}H & =-\sum_{i}\partial_{i}^{2}+2c\sum_{i<j}\delta(x_{i}-x_{j}),\\
c & =-\frac{2}{a_{p}}>0,
\end{aligned}
\label{eq:LL}
\end{equation}
\citep{Cheon1999,Sekino2021}. The interaction strength is therefore
characterized by the Lieb-Liniger parameter 
\begin{equation}
\gamma=\frac{c}{n}=\frac{2}{n|a_{p}|}=\frac{2\pi}{k_{F}|a_{p}|},\label{eq:gamma}
\end{equation}
where $n=k_{F}/\pi$ is the linear density. We measure the energy
in units of $E_{{\rm FG}}=N\varepsilon_{F}/3$ of the ideal Fermi
gas, with $\varepsilon_{F}=k_{F}^{2}$. The exact ground-state energy,
$E/N=n^{2}e(\gamma)$, follows from the Lieb equation \citep{Lieb1963},
and the chemical potential is $\mu=n^{2}[3e(\gamma)-\gamma e'(\gamma)]$.
The limits, 
\begin{align}
e(\gamma) & =\frac{\pi^{2}}{3}\Bigl(1-\frac{4}{\gamma}+\frac{12}{\gamma^{2}}+\cdots\Bigr) &  & (\gamma\gg1),\label{eq:eBCS}\\
e(\gamma) & =\gamma-\frac{4}{3\pi}\gamma^{3/2}+\Bigl(\frac{1}{6}-\frac{1}{\pi^{2}}\Bigr)\gamma^{2}+\cdots &  & (\gamma\ll1),\label{eq:eBose}
\end{align}
are listed in Table~\ref{tab:regimes}. In the fermionic representation,
the term $-4/\gamma$ in Eq.~(\ref{eq:eBCS}) gives the first-order
(Hartree-Fock) energy correction of the weakly attractive Fermi gas,
whereas the term $\gamma^{3/2}$ in Eq.~(\ref{eq:eBose}) corresponds
to the Bogoliubov, or Lee-Huang-Yang correction of the dual Bose gas.
In the following, we focus on the stable regime $a_{p}<0$.

\section{Mean-field theory}

\label{sec:MF} We calculate the grand thermodynamic potential within
the functional path-integral approach \citep{Diener2008,He2015,Hu2018}.
In the Nambu spinor basis $\Psi_{K}=(\psi_{K},\psi_{-K}^{\dagger})^{T}$,
with $K=(k,i\omega)$, the mean-field Green function at a uniform
real pairing field $\Delta_{0}$ is $\mathcal{G}(K)=(i\omega-h_{k})^{-1}$,
with 
\begin{equation}
\begin{aligned}h_{k} & =\xi_{k}\tau_{3}-\Delta_{0}k\,\tau_{1},\\
\xi_{k} & =k^{2}-\mu-\lambda\Delta_{0}^{2},
\end{aligned}
\label{eq:xi}
\end{equation}
where $\tau_{i}$ ($i=1,2,3$) are the Pauli matrices in the Nambu
spinor basis. It is readily seen that the three-body interaction contributes
already at the mean-field level by renormalizing the single-particle
energy $\xi_{k}$. Integrating out the fermionic degrees of freedom,
we obtain the zero-temperature mean-field grand thermodynamic potential:
\begin{equation}
\Omega_{{\rm MF}}=-\frac{\Delta_{0}^{2}}{8a_{p}}+\frac{1}{2}\sum_{k}\Bigl[\xi_{k}-E_{k}+\frac{\Delta_{0}^{2}}{2}\Bigr],\label{eq:OMF}
\end{equation}
where $\sum_{k}\equiv\int dk/2\pi$ (per unit length) and $E_{k}=(\xi_{k}^{2}+\Delta_{0}^{2}k^{2})^{1/2}$.
Here the linearly divergent terms of the kinetic energy, of the coupling
(\ref{eq:renorm}) and of the operator ordering cancel, and the integrand
decays as $k^{-2}$. The gap and number equations follow from $\partial\Omega_{{\rm MF}}/\partial\Delta_{0}=0$
and $n=-\partial\Omega_{{\rm MF}}/\partial\mu$, 
\begin{align}
-\frac{1}{4a_{p}} & =\sum_{k}\Bigl[\frac{k^{2}-2\lambda\xi_{k}}{2E_{k}}-\frac{1}{2}+\lambda\Bigr],\label{eq:gap}\\
n_{{\rm MF}} & =\frac{1}{2}\sum_{k}\Bigl(1-\frac{\xi_{k}}{E_{k}}\Bigr).\label{eq:num}
\end{align}
At $\lambda=1/4$ the energy spectrum simplifies to $E_{k}=[(k^{2}+\Delta_{0}^{2}/4-\mu)^{2}+\mu\Delta_{0}^{2}]^{1/2}$.
At resonance, the mean-field solution is given by $\mu=0$ and $\Delta_{0}=4n$,
with the momentum distribution $n_{k}=4n^{2}/(k^{2}+4n^{2})$. These
results are exact, as the energy and the chemical potential of the
ideal Bose gas vanish, and $n_{k}$ takes the Lorentzian form characteristic
of the fermionized ideal Bose gas \citep{Bender2005}. By contrast,
without the three-body coupling, mean-field theory yields a nonzero
chemical potential $\mu=0.74\varepsilon_{F}$ at resonance. Near resonance,
the mean-field theory reduces to the Gross-Pitaevskii theory of the
dual bosons, with $\mu=4n/|a_{p}|=2cn$ and $e(\gamma)=\gamma-\gamma^{2}/8$,
and therefore fails to capture the important $\gamma^{3/2}$ correction.
In the BCS limit, the pairing gap is exponentially small, $\Delta_{0}=(8/e)k_{F}e^{-\gamma/4}$,
and the mean-field energy is that of the ideal Fermi gas up to exponentially
small corrections, and misses the first-order term $-4/\gamma$. These
limiting results are summarized in Table~\ref{tab:regimes}.

\section{Gaussian pair fluctuations}

\label{sec:GPF}

\subsection{Fluctuation matrix}

Let us now consider the fluctuation contribution to the thermodynamic
potential. Within the functional path-integral approach, the Gaussian
fluctuations around the saddle point $\eta=\Delta-\Delta_{0}$ give
rise to \citep{Hu2006,Diener2008,He2015,Hu2018} 
\begin{equation}
\Omega_{{\rm GF}}=\frac{1}{2}\sum_{Q}\ln\det\mathbf{M}(Q)\,e^{i\nu0^{+}},\label{eq:OGF}
\end{equation}
where $Q=(q,i\nu)$, $\sum_{Q}\equiv\sum_{q}\int d\nu/2\pi$, and
$\mathbf{M}(Q)$ is the inverse pair propagator in the Nambu spinor
basis. The fluctuation couples to the fermions through the vertices
\citep{Hu2018} 
\begin{equation}
\begin{aligned}\Gamma & =-k\,\tau_{+}-\lambda\Delta_{0}\tau_{3},\\
\bar{\Gamma} & =-k\,\tau_{-}-\lambda\Delta_{0}\tau_{3},
\end{aligned}
\label{eq:vertex}
\end{equation}
where $k$ is the relative momentum of the pair and $\tau_{\pm}=(\tau_{1}\pm i\tau_{2})/2$.
The first term is the standard $p$-wave pairing vertex, the second
is the density vertex of the three-body coupling. The three-body term
also gives a local quartic vertex $-\lambda|\eta|^{2}\psi^{\dagger}\psi$,
whose expectation value adds $-\lambda n_{{\rm MF}}$ to $M_{11}$.
By introducing the notations, $K_{\pm}=K\pm Q/2$, $\sum_{\omega}\equiv\int d\omega/2\pi$
and $\sum_{K}\equiv\sum_{k}\sum_{\omega}$, the matrix elements take
the form, 
\begin{align}
M_{11}(Q) & =-\frac{1}{8a_{p}}-\lambda n_{{\rm MF}}\nonumber \\
 & \quad+\frac{1}{2}\sum_{k}\Bigl[\frac{1}{2}+\sum_{\omega}{\rm tr}\bigl[\mathcal{G}(K_{-})\bar{\Gamma}\mathcal{G}(K_{+})\Gamma\bigr]\Bigr],\label{eq:M11}\\
M_{12}(Q) & =\frac{1}{2}\sum_{K}{\rm tr}\bigl[\mathcal{G}(K_{-})\bar{\Gamma}\mathcal{G}(K_{+})\bar{\Gamma}\bigr],\label{eq:M12}
\end{align}
$M_{22}(Q)=M_{11}(-Q)$, and $M_{21}$ is Eq.~(\ref{eq:M12}) with
$\bar{\Gamma}\to\Gamma$. The term $1/2$ inside the square bracket
of Eq.~(\ref{eq:M11}) comes from the renormalization (\ref{eq:renorm})
and makes the momentum sum convergent. Compared with the $s$-wave
case, $\mathbf{M}$ has two new features: the pairing vertex is proportional
to the relative momentum of the pair \citep{Hu2018}, and the three-body
term couples the fluctuations to the density. The overall structure
of $\mathbf{M}$ is nevertheless that of the $s$-wave case. After
the frequency sums, $\mathbf{M}$ becomes a sum over the relative
momentum $k$ of a pair of quasiparticles with momenta $k_{\mp}=k\mp q/2$
and total energy $W=E_{k_{-}}+E_{k_{+}}$. The pole terms $1/(i\nu\mp W)$
are weighted by the squares of the amplitudes for creating ($A$)
and annihilating ($B$) the pair, 
\begin{align}
A_{k}(q) & =k\,u_{k_{-}}u_{k_{+}}+\lambda\Delta_{0}\bigl(u_{k_{-}}v_{k_{+}}+v_{k_{-}}u_{k_{+}}\bigr),\nonumber \\
B_{k}(q) & =k\,v_{k_{-}}v_{k_{+}}-\lambda\Delta_{0}\bigl(u_{k_{-}}v_{k_{+}}+v_{k_{-}}u_{k_{+}}\bigr).\label{eq:AB}
\end{align}
Here, we have used the coherence factors 
\begin{equation}
\begin{aligned}u_{k} & =\sqrt{\tfrac{1}{2}\bigl(1+\xi_{k}/E_{k}\bigr)},\\
v_{k} & ={\rm sgn}(k)\sqrt{\tfrac{1}{2}\bigl(1-\xi_{k}/E_{k}\bigr)},
\end{aligned}
\end{equation}
with $v_{k}$ odd in $k$ and $u_{k}v_{k}=\Delta_{0}k/2E_{k}$. More
explicitly, the matrix elements are given by, $M_{11}=-1/8a_{p}-\lambda n_{{\rm MF}}+\sum_{k}[\frac{1}{4}+\frac{1}{2}A_{k}^{2}/(i\nu-W)-\frac{1}{2}B_{k}^{2}/(i\nu+W)]$
and $M_{12}=\sum_{k}A_{k}B_{k}W/(\nu^{2}+W^{2})$. In the $s$-wave
case the corresponding amplitudes of $A_{k}(q)$ and $B_{k}(q)$ are
replaced by $u_{k_{-}}u_{k_{+}}$ and $v_{k_{-}}v_{k_{+}}$. In the
$p$-wave case here, the additional factor $k$ in $A_{k}(q)$ and
$B_{k}(q)$ comes from the $p$-wave vertex \citep{Hu2018}, and the
terms proportional to $\lambda\Delta_{0}$ from the density vertex
of the three-body coupling. We verified that $\det\mathbf{M}(0)=0$,
as required by the Goldstone mode, and that $M_{11}+M_{12}$ at $Q=0$
reproduces the curvature of $\Omega_{{\rm MF}}$ with respect to $\Delta_{0}$,
corresponding to the Higgs mode. As in 3D, $M_{11}$ grows as $(q^{2}/4-i\nu/2)^{1/2}$
at large $Q$, and as a result Eq.~(\ref{eq:OGF}) can be evaluated
with the standard convergence-factor treatment \citep{Diener2008,He2015,Hu2018}.

We solve the number equation $n=-\partial(\Omega_{{\rm MF}}+\Omega_{{\rm GF}})/\partial\mu$
for $\mu$, with the gap fixed by the mean-field gap equation, which
guarantees the gapless Goldstone mode \citep{Hu2006,Diener2008}.
We consider also Tan's contact, defined by the tail $n_{k}\to\mathcal{C}/k^{2}$
of the momentum distribution \citep{Tan2008a,Barth2011,PanChenCui2018,Yin2018}.
It can be numerically calculated from the adiabatic relation, $\mathcal{C}=-2\,\partial\Omega/\partial(1/a_{p})$
at fixed $\mu$. At the mean-field level, we find $\mathcal{C}_{{\rm MF}}=\Delta_{0}^{2}/4$.

\begin{figure*}[t]
\centering{}\includegraphics[width=1\textwidth]{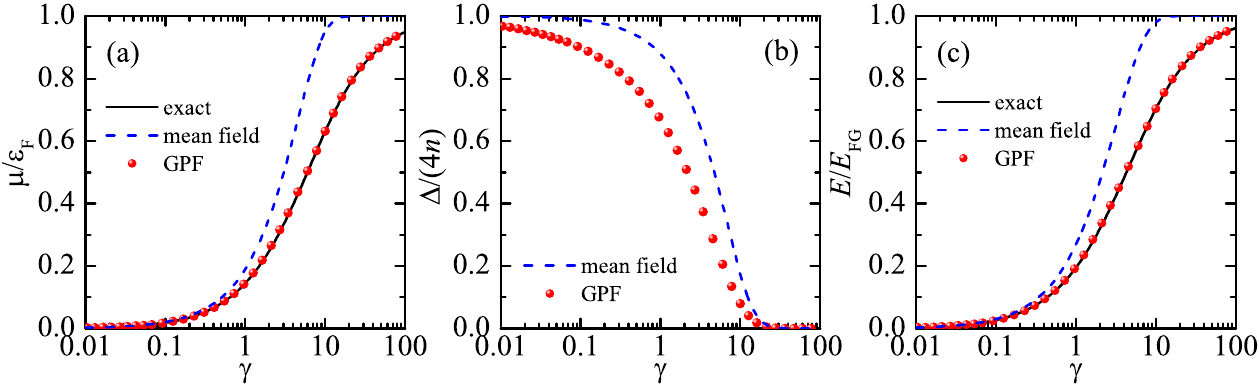} \caption{Zero-temperature (a) chemical potential $\mu/\varepsilon_{F}$, (b)
pairing gap $\Delta_{0}/(4n)$ and (c) energy per particle $E/E_{{\rm FG}}$
of the 1D $p$-wave Fermi gas as a function of $\gamma=2\pi/(k_{F}|a_{p}|)$:
exact Bethe ansatz (black), mean field (blue dashed) and GPF (red
circles). The resonance (ideal Bose gas) is at $\gamma\to0$ and the
BCS (Tonks-Girardeau) limit at $\gamma\to\infty$. In (b), $\Delta_{0}$
is the mean-field gap and $n$ the density of each theory; $\Delta_{0}=4n$
at resonance.}
\label{fig2} 
\end{figure*}

\subsection{Ultraviolet logarithm and the three-body coupling}

The essential role of the three-body coupling discussed in the Introduction
section is best demonstrated by the ultraviolet behavior of Eq.~(\ref{eq:OGF}).
At large $q$, $\Omega_{{\rm GF}}$ is dominated by the pole term
$-\frac{1}{2}\sum_{q}\sum_{k}B_{k}(q)^{2}/M_{11}(q,i\nu\!=\!-W)$,
with the pair-annihilation amplitude $B_{k}(q)$ of Eq.~(\ref{eq:AB})
and the two-quasiparticle energy $W$. To examine its asymptotic behavior,
we consider a configuration in which one quasiparticle has a small
momentum, $p=k-q/2\sim k_{F}$, while the other carries a large momentum,
$k+q/2\simeq q$. Although the coherence factor of the fast quasiparticle
decays as $v_{k_{+}}\simeq\Delta_{0}/2q$, the $p$-wave vertex grows
as $k\simeq q/2$. These two factors compensate, leaving a finite
asymptotic pair-annihilation amplitude: $B_{k}(q)\simeq\Delta_{0}v_{p}(1/4-\lambda)$.
Using the corresponding asymptotic form $M_{11}(q,i\nu\!=\!-q^{2})\simeq\sqrt{3}q/16$,
we obtain the following leading ultraviolet contribution, 
\begin{align}
\Omega_{{\rm GF}} & \simeq-\frac{\Delta_{0}^{2}n_{{\rm MF}}}{\sqrt{3}}\Bigl(1-\frac{v_{3}}{2}\Bigr)^{2}\int^{\Lambda}\frac{dq}{\pi q}\nonumber \\
 & =-\frac{\Delta_{0}^{2}n_{{\rm MF}}}{\sqrt{3}\,\pi}\Bigl(1-\frac{v_{3}}{2}\Bigr)^{2}\ln\Lambda.\label{eq:log}
\end{align}
This divergence is precisely the three-body logarithm of Ref.~\citep{Sekino2021},
manifested here in the many-body grand thermodynamic potential. It
vanishes if and only if $v_{3}=2$, so the $q$-dependent integrand
then decays as $q^{-3}$.

\section{Results}

\label{sec:results} We perform numerical calculations following the
procedure established in Ref. \citep{Hu2018}. In particular, the
frequency integral in $\mathbf{M}$ is evaluated using Gauss-Legendre
quadrature, with the high-frequency tail treated analytically following
Ref. \citep{Hu2018}. The exact Lieb-Liniger energy is obtained by
numerically solving the Bethe ansatz equation on a discretized grid
of several hundred nodes. The resulting numerical solution correctly
reproduces the expected limiting behaviors given by (\ref{eq:eBCS})
and (\ref{eq:eBose}).

\subsection{Equation of state}

Figure~\ref{fig2} shows the zero-temperature chemical potential,
pairing gap and energy across the crossover. Mean-field theory captures
the correct limiting behavior at both ends of the crossover: it is
exact at resonance and recovers the ideal Fermi-gas limit in the BCS
regime. However, its predictions become quantitatively inaccurate
away from these limits. In particular, it fails to capture the leading-order
energy correction in the BCS regime and misses the Bogoliubov correction
in the Bose regime of weakly interacting bosons. As a result, the
mean-field energy and chemical potential are close to the free-fermion
values already at $\gamma\simeq10$, whereas the exact results exhibit
a much slower convergence toward the ideal Fermi-gas limit.

Gaussian pair fluctuations largely eliminate such a discrepancy. On
the scale of Fig.~\ref{fig2}, the GPF chemical potential and energy
cannot be distinguished from the exact results. The inclusion of pairing
fluctuations also leads to a depletion of the pair condensate. Accordingly,
at the GPF density, the normalized gap $\Delta_{0}/(4n)$ decreases
smoothly from its resonance value of unity, and is much smaller than
the mean-field prediction at the crossover {[}Fig.~\ref{fig2}(b){]}.

\begin{figure}[t]
\centering{}\includegraphics[width=0.5\textwidth]{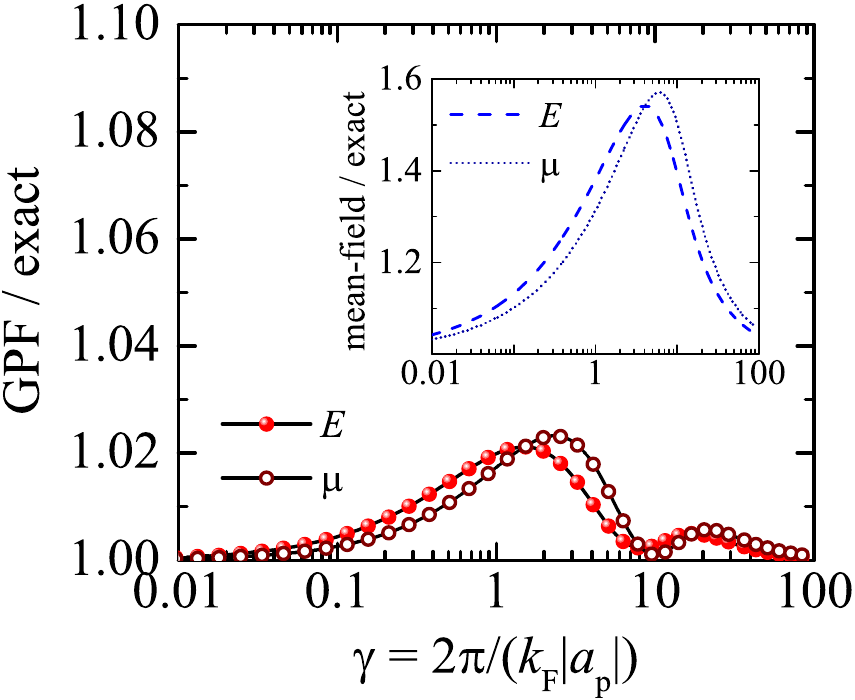} \caption{Ratio of the GPF energy (filled circles) and chemical potential (open
circles) to the exact Bethe-ansatz results as a function of $\gamma$.
Inset: the same ratios for the mean-field theory, energy (dashed)
and chemical potential (dotted).}
\label{fig3} 
\end{figure}

Figure~\ref{fig3} provides a quantitative assessment of the accuracy
of the GPF theory. The deviations of the GPF energy and chemical potential
from their exact values do not exceed $2.1\%$ and $2.3\%$, at $\gamma\simeq1.5$
and $2.4$, respectively, and systematically lie above the exact results.
By contrast, the mean-field theory (inset) substantially overestimates
these quantities, with deviations reaching up to about $50\%$ near
$\gamma\simeq4$.

The accuracy of the GPF theory in the crossover regime relies on its
controlled behavior in both limiting regimes. In the weakly coupling
BCS regime (Regime I), the ladder resummation in $\mathbf{M}$ renormalizes
the bare interaction in terms of the scattering length, allowing the
GPF energy to reproduce the exact first-order correction. To quantify
its higher-order accuracy, we fit our numerical data in the BCS limit
to $E/E_{{\rm FG}}=1+d_{1}/\gamma+d_{2}/\gamma^{2}+d_{3}/\gamma^{3}$.
The fit gives $d_{1}=-3.9994$, in excellent agreement with the exact
value $d_{1}=-4$. Fixing $d_{1}=-4$ , we obtain $d_{2}\simeq17.3$,
compared with the exact value $d_{2}=12$. The first deviation thus
appears only at second order. In the regime III of weakly interacting
bosons, the bare fermionic attraction is strong, whereas the dual
bosons are weakly interacting. The Goldstone mode associated with
the pairing field therefore plays the role of the Bogoliubov phonon
of the dual bosons. A fit of the GPF energy at $\gamma<0.2$ to $e(\gamma)=\gamma+c_{3/2}\gamma^{3/2}+c_{2}\gamma^{2}$
yields $c_{3/2}=-0.42446$, which reproduces the Lee-Huang-Yang coefficient
$-4/(3\pi)=-0.42441$ to four significant digits. As in the BCS regime,
the first deviation occurs at second order: we obtain $c_{2}=0.122$,
compared with the exact value $1/6-1/\pi^{2}=0.065$. 

The Lee-Huang-Yang term in the GPF could be derived analytically.
At resonance with $v_{3}=2$, the mean-field quasiparticle spectrum
takes the free-particle form, $E_{k}=k^{2}+\Delta_{0}^{2}/4$, and
the pole of the GPF pair propagator lies exactly at the real frequency
$\omega=q^{2}$. Thus, the Goldstone mode is the free dual boson,
of mass $m$ and density $n$, rather than a molecular excitation.
Away from resonance, its dispersion acquires the Bogoliubov form $\omega_{q}^{2}=c_{s}^{2}q^{2}+q^{4}$,
with the sound velocity $c_{s}^{2}=2n\,\partial\mu/\partial n=4\gamma n^{2}$.
The non-analytic $\gamma^{3/2}$ term originates entirely from low-momentum
modes with $q\sim n\sqrt{\gamma}$, well below the pair-breaking continuum.
Their zero-point energy $\frac{1}{2}\sum_{q}(\omega_{q}-q^{2}-c_{s}^{2}/2)=-\frac{4}{3\pi}\gamma^{3/2}n^{3}$
is exactly the Lee-Huang-Yang correction. In contrast, the coefficient
$c_{2}$ receives contributions from the entire momentum range, including
the two-particle continuum, and thus it is difficult to obtain an
analytical expression.

As the GPF errors are of second order in the relevant small parameters
in both limiting regimes, the deviations in the crossover region are
expected to remain small. This expectation is clearly confirmed from
Fig.~\ref{fig3}. The deviation grows smoothly from either limits,
reaching a maximum of about $2\%$ at $\gamma\simeq1.5$--$2.4$,
with no indication of a breakdown of the theory at strong coupling.
Establishing this quantitative accuracy across the entire crossover
is the central result of this work.

\subsection{Contact}

\begin{figure}[t]
\centering{}\includegraphics[width=0.5\textwidth]{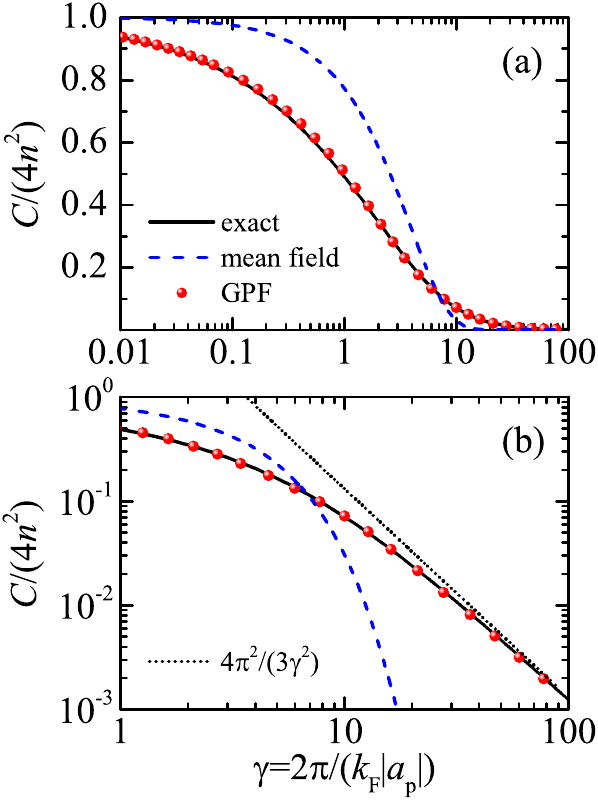} \caption{Tan's contact $\mathcal{C}/(4n^{2})$ at zero temperature as a function
of $\gamma$, on (a) linear and (b) logarithmic scales: exact Bethe
ansatz (black), mean field (blue dashed) and GPF (red circles). The
dotted line in (b) is the exact asymptote $4\pi^{2}/(3\gamma^{2})$
in the BCS limit.}
\label{fig4} 
\end{figure}

Tan's contact provides a more stringent test of the theory, as it
is determined by the derivative of the energy with respect to the
interaction strength. For the dual Bose gas the exact contact is $\mathcal{C}/(4n^{2})=e'(\gamma)$.
In mean-field theory, the contact is $\mathcal{C}_{{\rm MF}}=\Delta_{0}^{2}/4$,
which becomes exponentially small in the BCS regime. Figure~\ref{fig4}
shows that it is far from the exact contact at all couplings except
near resonance. The GPF contact, in contrast, agrees with the exact
result within about $3\%$ for all $\gamma$. Moreover, it approaches
the exact asymptote $\mathcal{C}/(4n^{2})\to4\pi^{2}/(3\gamma^{2})$
in the BCS limit {[}see Fig.~\ref{fig4}(b){]}, which follows from
the first-order energy in Eq.~(\ref{eq:eBCS}).

\section{Discussion}

\label{sec:discussion} Our results confirm the long-standing expectation
for the BEC-BCS crossover. GPF theory is controlled in both limits.
In the BCS limit it improves on mean-field theory by including first-order
interaction energy, while in the another limit of weakly interacting
bosons it reduces to Bogoliubov theory despite strong bare fermionic
attraction. Errors at both ends are second order, and it interpolates
across the strongly interacting crossover with at most a few percent
error. Here, the essential ingredient is that the strong-coupling
end of the $p$-wave crossover is a weakly interacting Bose gas {[}regime
(III) of Fig.~\ref{fig1}{]}. The crossover ends at resonance in
an ideal Bose gas, which the mean-field theory with the three-body
coupling describes exactly and where Gaussian fluctuations provide
the controlled Lee-Huang-Yang correction. Our argument depends on
this crucial property, and would not apply if the paired end of the
crossover is itself strongly correlated. In 2D and 3D, the molecules
in the BEC limit form a weakly interacting Bose gas, and the BCS limit
is again weakly coupled. The 1D $p$-wave gas is therefore a representative
exactly solvable case for the BEC-BCS crossover in higher dimensions,
and our results support the use of the GPF theory there, as a quantitatively
reliable starting point.

For duality, it might be amazing that a theory of Cooper pairs describes
bosons without internal structure. The correct understanding, however,
is that the duality maps one fermion onto one boson of the same mass
and density, not a Cooper pair onto a boson, and the GPF theory fully
respects this fact. At resonance the pole of the pair propagator is
located at $\omega=q^{2}$, the free dispersion of a particle of mass
$m$. The incorrect mapping of a molecule of mass $2m$ would instead
give rise to $q^{2}/2$. On the other hand, near resonance the sound
velocity is fixed by the full density $n$. For bosons of mass $M_{B}$
and sound velocity $c_{s}$, the Lee-Huang-Yang correction is $-(2/3\pi)M_{B}^{2}c_{s}^{3}$
(with $\hbar=1$), so the picture of molecular bosons would overestimate
the Lee-Huang-Yang term by a factor of four. Qualitatively, we may
interpret the pairing field as the square of the boson field. Let
us recall the key fact that the pairing field couples to the contact
pair operator $\varphi\propto\psi\partial_{x}\psi$ of the $p$-wave
interaction. The Bose-Fermi mapping takes it to the contact pair $\phi_{B}^{2}$
of the bosons. In the bosonic language, hence $\Delta$ is the Hubbard-Stratonovich
field of the $\delta$ interaction in the pair channel, $\Delta\sim\phi_{B}^{2}$.
Around a (quasi-)condensate amplitude $\phi_{0}$, its Gaussian fluctuation
$\delta(\phi_{B}^{2})\simeq2\phi_{0}\,\delta\phi_{B}$ is the fluctuation
of a single boson, the partner being drawn from the condensate. The
GPF theory is thus the Bogoliubov theory of the dual bosons. This
explains why it recovers the Lee-Huang-Yang correction exactly. Near
resonance the pairs are also not large. For instance, with $u_{k}v_{k}=\Delta_{0}k/2E_{k}$
and $E_{k}=k^{2}+4n^{2}$, the pair amplitude should decay as $e^{-2n|x|}$,
over half the mean inter-particle distance. Thus, their internal structure
appears only at shorter wavelengths.

It is useful to emphasize that the three-body coupling plays a crucial
role. It is required for the GPF theory to be free from divergence,
shifts the single-particle energy at the mean-field level, and also
affects the energy at second order on the BCS side. As the duality
requires the three-body coupling, the same coupling must be kept in
any fermionic many-body treatment of the 1D $p$-wave gas, including
mean-field and strong-coupling studies of the topological superfluid
\citep{Tajima2022,GuoTajima2022,Tajima2023,Tajima2024}. In realistic
quasi-1D systems, where the three-body parameter is set by the short-range
physics, our results suggests that it could strongly affect the underlying
thermodynamics.

We also note that in a strictly 1D system there is no true long-range
order. The pairing parameter $\Delta_{0}$ is the saddle point of
the functional path-integral rather than an order parameter, and the
exact ground state is a Luttinger liquid. The accuracy of the GPF
theory shows that Gaussian fluctuations around such a saddle point,
which include the gapless phonon, nevertheless capture the essential
equation of state.

\section{Conclusions}

\label{sec:conclusions} We have benchmarked mean-field and Gaussian
pair fluctuation theories against the exact solution of the one-dimensional
spin-polarized Fermi gas with a $p$-wave interaction, which is dual
to the Lieb-Liniger Bose gas. The fermionic field theory requires
the marginal three-body coupling identified by Sekino and Nishida.
Without this coupling, the GPF grand potential exhibits a logarithmic
ultraviolet divergence. Including the three-body interaction, we find
that GPF theory is controlled in both limiting regimes of the crossover,
reproducing the exact leading-order energy correction of the weakly
attractive Fermi gas and the Lee-Huang-Yang correction of the weakly
interacting Bose gas. Remarkably, it also remains quantitatively accurate
throughout the strongly interacting regime, reproducing the exact
energy, chemical potential, and Tan's contact to within approximately
$3\%$. By comparison, mean-field theory, despite being exact at resonance,
deviates from the exact results by as much as about $50\%$.

Our results thus provide a stringent confirmation of the long-standing
expectation that a theory controlled in both weak-coupling limits
of the BEC-BCS crossover can accurately describe the strongly interacting
regime in between. The remaining discrepancies arise at second order
in the BCS and Bose limits, providing clear targets for systematic
improvements beyond GPF theory \citep{Mulkerin2016}, which we leave
for future work. 
\begin{acknowledgments}
This research was supported by the Australian Research Council's (ARC)
Discovery Program, Grants Nos. DP240100248 (X.-J.L.) and DP240101590
(H.H.). 
\end{acknowledgments}

\end{document}